\documentclass[reprint,amsmath,amssymb,aps,pra]{revtex4-2}
\usepackage{graphicx,booktabs,subcaption,microtype,xcolor}
\definecolor{ink}{HTML}{203C53}
\usepackage[colorlinks=true,linkcolor=ink,citecolor=ink,urlcolor=ink]{hyperref}

\hypersetup{pdftitle={A Reconfigurable Adaptive-Threshold Analog Winner-Take-All Architecture for Generalized Potts Optimization}}
\newcommand{\Vdd}{V_{\mathrm{DD}}}

\begin{document}

\title{A Reconfigurable Adaptive-Threshold Analog Winner-Take-All Architecture for Generalized Potts Optimization}

\hypersetup{pdfauthor={Zhi Huang, Tianchen Wang, Hui Wu, Michael Huang}}
\author{Zhi Huang}
\email{zhuang61@ur.rochester.edu}
\author{Tianchen Wang}
\email{twang105@ur.rochester.edu}
\author{Hui Wu}
\email{hui.wu@rochester.edu}
\author{Michael Huang}
\email{michael.huang@rochester.edu}
\affiliation{Department of Electrical and Computer Engineering, University of Rochester, Rochester, New York, USA}

\begin{abstract}
Physical optimizers specialize hardware around an energy model,
yet the dominant Ising substrates expose only binary spins.
In a one-hot encoding, each categorical variable must be rebuilt
from several spins and held together by penalty couplings.
The machine must repair violations of the encoding while it searches.
We propose a CMOS-compatible analog Potts dynamical system whose
physical state is natively categorical. A reconfigurable array of
winner-take-all (WTA) channels implements the categorical dynamics.
Programmable switches set the number of competing channels in each
node, and signed resistive couplers carry weighted interactions
between nodes. We propose an adaptive threshold that regulates the total output
of each node as its inputs change. In addition, a reinforcement path with
programmable strength in each branch to suppress noise-induced oscillation
between channels with nearly equal inputs. Transistor-level simulations
demonstrate stable, adaptive winner selection. In behavioral
simulations, we compared WTA Potts with categorical-native simulated
annealing and competing Ising and Potts machines. With $1~\mu$s
of evolution, WTA Potts produced the
most valid colorings across all benchmark graphs and averaged at least 43\% fewer
conflicts than the baselines. In protein side-chain packing, WTA Potts achieved the lowest optimality gap on 29 of 30 benchmark instances, reaching the global optimum on 14.
Matching node widths to the available choices frees hardware channel requirements by 82.5\% relative to fixed-width nodes. These results demonstrate a practical, resource-efficient approach to combinatorial optimization that makes categorical choice a native operation of the hardware.
\end{abstract}


\maketitle

\section{Introduction}
\label{sec:introduction}

Domain-specific accelerators gain efficiency by tailoring hardware to the
structure of a
workload~\cite{darksilicon_2011,tpu_2017,fpga_specialization_2015,ml_acceleration_2014}.
Physics-inspired computers carry this idea further by programming an objective into a
dynamical system whose relaxation performs the search. Ising machines are the
most prominent realization of this approach and have been built across a range
of substrates~\cite{mohseni_ising_machines_2022}, from superconducting quantum
annealers~\cite{johnson_quantum_annealing_2011} and optical machines with
100,000 spins~\cite{inagaki_cim_2016,honjo_cim_2021} to memristor networks that
anneal on intrinsic device noise~\cite{cai_memristor_hopfield_2020}, coupled
ring-oscillator arrays~\cite{moy_oscillator_2022}, CMOS annealing chips
holding tens of thousands of
spins~\cite{yamaoka_cmos_annealing_2016,aramon_digital_annealer_2019}, and CMOS-compatible
analog circuits~\cite{afoakwa_brim_2021}.

Yet specialization is only as direct as the variables a machine can
represent. Ising hardware evolves pairwise binary spins, while many
optimization problems call for a choice among several colors,
labels, assignments, or route positions. A common way to represent one such choice is
to assign a spin to each possible state and add a quadratic penalty
that favors exactly one active spin~\cite{binary_integer_encodings}.
During a finite anneal, the machine must repair violations of the
encoding while it searches for a good solution in an unnecessarily enlarged state space.

Recent hardware has begun to treat multi-state variables more directly.
Hybrid physical-digital Potts solvers, SPAD-driven annealers, and probabilistic processors have demonstrated categorical
optimization across optical, stochastic, and digital
substrates~\cite{hybrid_potts_solver,spad_potts_annealer,extended_variable_probabilistic_computing}.

An useful general-purpose analog Potts machine must accommodate heterogeneous categorical variables, maintain reliable winner selection as interactions change, and perform recurrent optimization without repeated digital intervention. Our architecture addresses these requirements through reconfigurable channel partitioning, adaptive-threshold competition, and continuously coupled analog dynamics.

One winner-take-all (WTA) channel is assigned to each state of a variable. Programmable switches define which channels compete, and signed resistive couplers carry their outputs to other nodes. We derive a rule for setting the strength of local reinforcement to suppress noise-induced switching between nearly tied channels. When the reinforcement margin is smaller than the smallest voltage lead that signals an improvement, every node in a matched circuit must select a best response at a noiseless one-hot equilibrium. 

We validate winner retention and replacement through transistor-level simulations. We further evaluate the competitiveness of the integrated dynamical system through behavioral simulations on graph coloring and protein side-chain packing problems. Graph coloring admits a natural formulation as a standard Potts objective, with well-established benchmark suites and a wide range of baseline methods, making it an ideal testbed for assessing optimization performance. Protein side-chain packing, in contrast, represents a practical real-world optimization problem that extends beyond the standard Potts formulation, requiring heterogeneous state variables and state-dependent weighted interactions. These requirements naturally align with the generalized Potts formulation supported by our architecture, allowing us to demonstrate both its computational competitiveness and its broader applicability to real-world optimization problems.

\section{Background}
\label{sec:background}

\subsection{Binary Pairwise Optimization with the Ising Model}

The Ising model is the standard abstraction of physical optimization. It describes $N$ binary spins $\sigma_i\in\{-1,+1\}$ whose energy
\begin{equation}
H_{\mathrm{Ising}}(\boldsymbol{\sigma})
=
-\sum_{\{i,j\}\in\mathcal{E}} J_{ij}\sigma_i\sigma_j
-\sum_{i\in\mathcal{V}} h_i\sigma_i
\label{eq:ising_hamiltonian}
\end{equation}
is set by symmetric couplings $J_{ij}$ on the interaction set $\mathcal{E}$ and by local fields $h_i$ on the variable set $\mathcal{V}$. An Ising machine is a physical system that relaxes toward low values of Eq.~\eqref{eq:ising_hamiltonian}, and its low-energy configurations are read out as candidate solutions. Its appeal lies in the simplicity of the interface, because any objective that can be written as a quadratic function of binary variables is programmed by loading $J$ and $h$.

\subsection{Multistate Optimization with the Standard Potts Model}

Many problems are not intrinsically binary. The Potts model keeps the pairwise structure of Eq.~\eqref{eq:ising_hamiltonian} but lets each variable occupy one of $q$ states, $x_i\in\{0,1,\dots,q-1\}$, with energy
\begin{equation}
H_{\mathrm{Potts}}(\mathbf{x})
=
-\sum_{\{i,j\}\in\mathcal{E}} J_{ij}\delta(x_i,x_j)
-\sum_{i\in\mathcal{V}} h_i(x_i),
\label{eq:potts_standard}
\end{equation}
where the Kronecker delta rewards or penalizes two neighbors for agreeing and $h_i(x_i)$ is a state-dependent bias. This standard form suffices for graph coloring but is too restrictive for problems in which different pairs of states carry different costs, or in which variables do not all have the same number of states. Letting $x_i\in\mathcal{S}_i=\{0,1,\dots,q_i-1\}$ and giving every pair of states its own interaction leads to the generalized Hamiltonian
\begin{equation}
H_{\mathrm{P}}(\mathbf{x})
=
-\sum_{\{i,j\}\in\mathcal{E}} J_{ij}(x_i,x_j)
-\sum_{i\in\mathcal{V}} h_i(x_i),
\label{eq:potts_generalized}
\end{equation}

in which a positive $J_{ij}(a,b)$ favors the pair $(x_i,x_j)=(a,b)$ by
lowering the energy, a negative one penalizes it, and symmetry requires
$J_{ij}(a,b)=J_{ji}(b,a)$. The Ising model is the two-state special case,
since with $q_i=2$ and $\sigma_i=2x_i-1$, any two-state interaction folds into
an Ising coupling and bias up to an additive constant.

\subsection{Categorical Variables in Binary Hardware}
\label{subsec:encoding_overhead}

\begin{figure*}[htpb]
    \centering
    \begin{subfigure}[t]{0.32\textwidth}
        \centering
        \includegraphics[width=\textwidth]{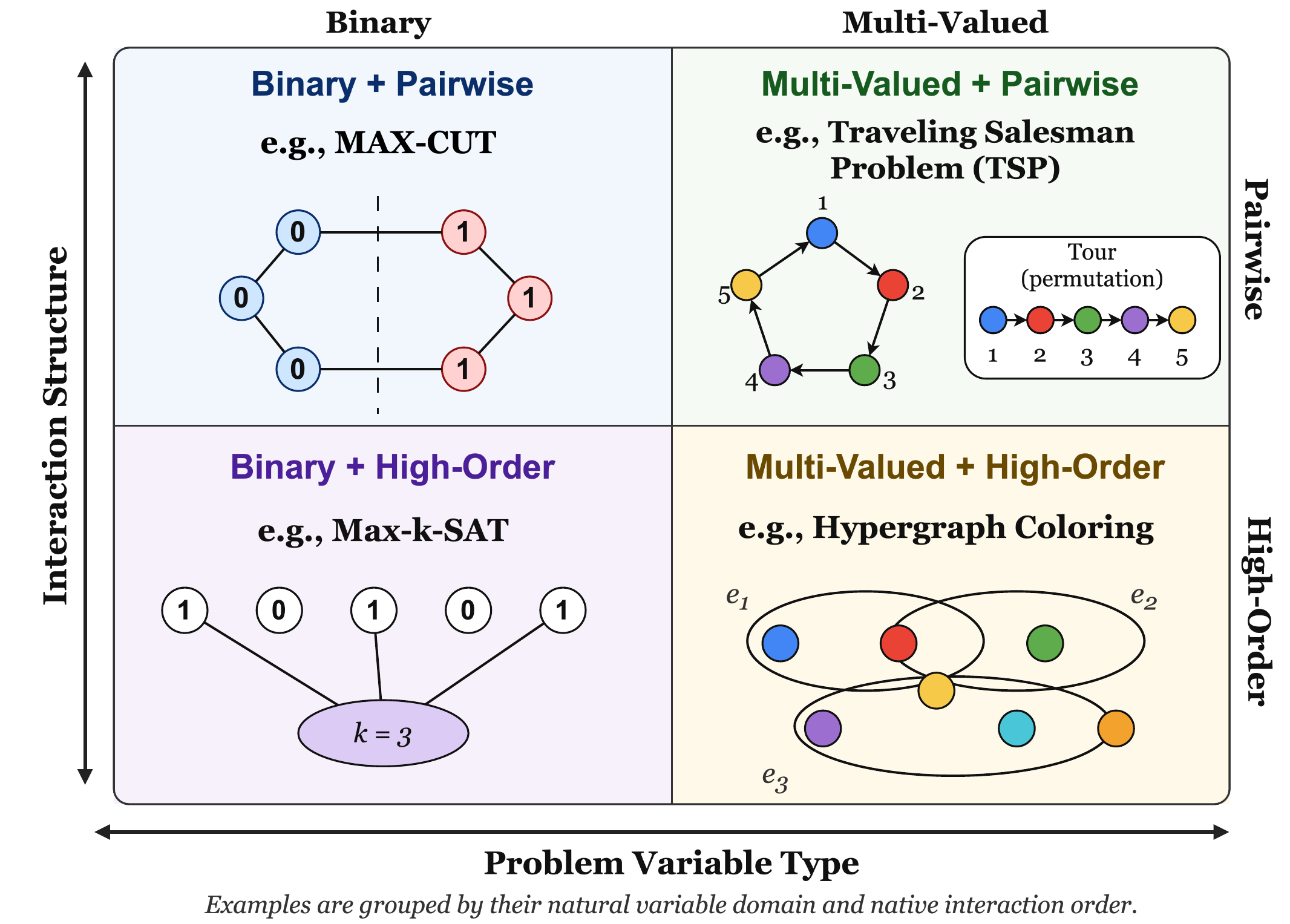}
        \caption{COP representation classes}
        \label{fig:cop_classes}
    \end{subfigure}
    \hfill
    \begin{subfigure}[t]{0.34\textwidth}
        \centering
        \includegraphics[width=\textwidth]{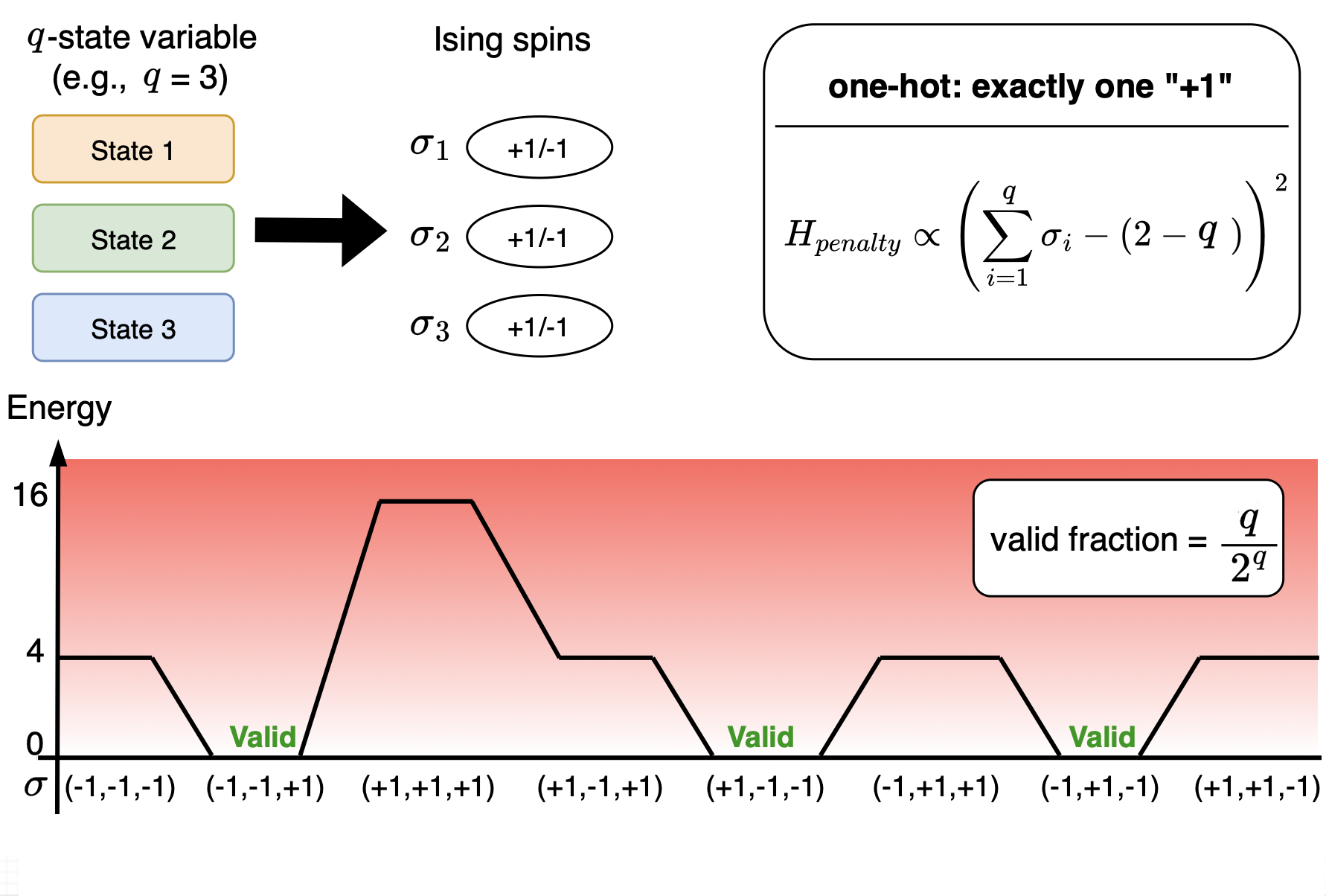}
        \caption{Invalid states in one-hot encoding}
        \label{fig:one_hot_invalid}
    \end{subfigure}
    \hfill
    \begin{subfigure}[t]{0.32\textwidth}
        \centering
        \includegraphics[width=\textwidth]{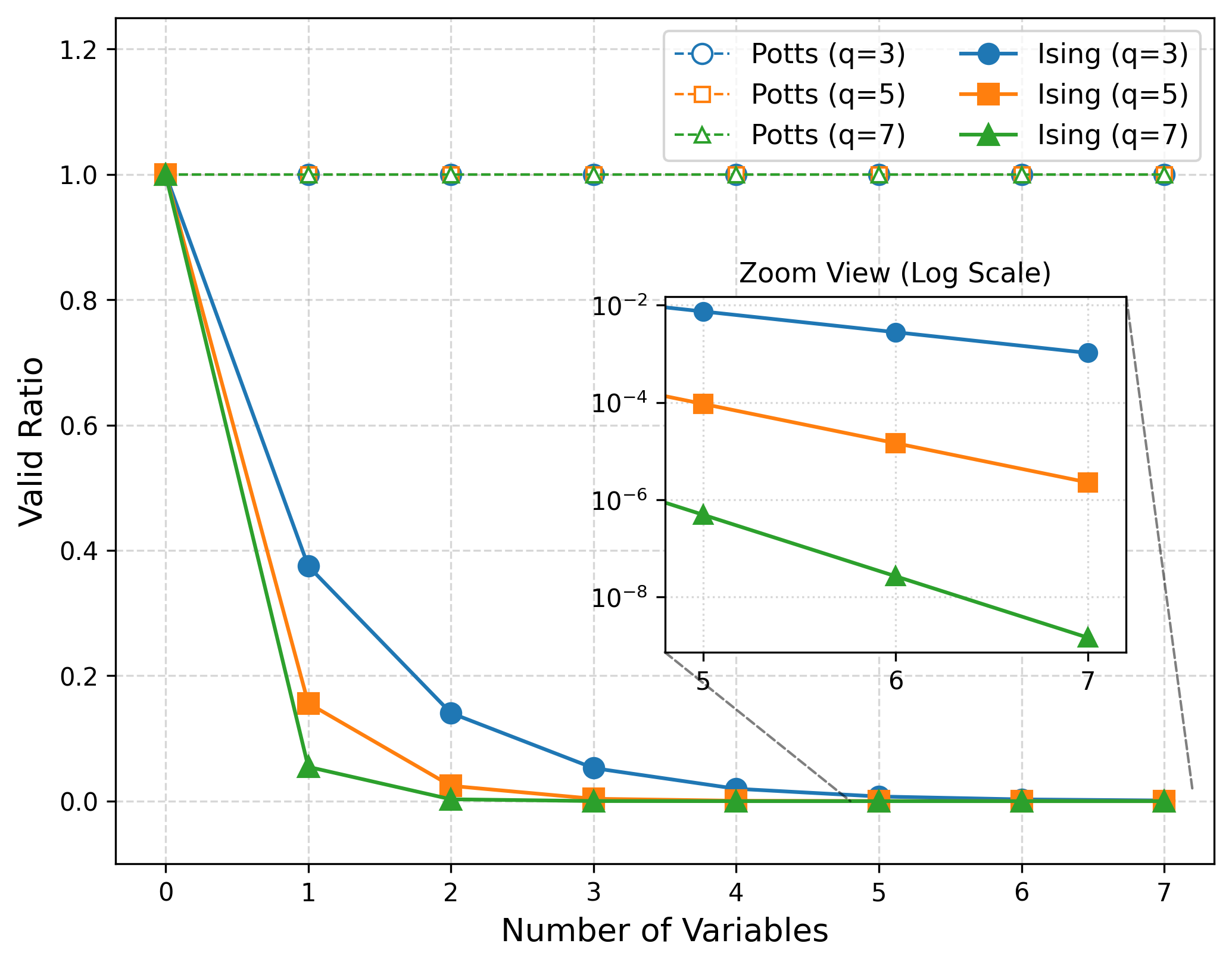}
        \caption{Exponential valid-space collapse}
        \label{fig:valid_space_collapse}
    \end{subfigure}

    \caption{
    Representation mismatch between categorical COPs and binary Ising embeddings.}
    \label{fig:representation_mismatch}
\end{figure*}

Figure~\ref{fig:cop_classes} arranges combinatorial optimization problems
along two axes. The first is the representation of the variables, which are
binary in cuts and partitions and multi-valued wherever a decision selects one
of several alternatives, such as a color for a vertex, a label for a pixel, or
a position for a city. The second is the representation of the couplings,
which are pairwise when the objective is a sum over pairs of variables and
higher-order when a single term couples three or more. Binary pairwise
problems map directly onto Ising spins, and higher-order objectives can be
brought into pairwise form through auxiliary variables and
penalties~\cite{boros_hammer_2002,lucas_ising_formulations_2014,bybee_higher_order_2023},
so that the pairwise machinery of both models applies to them at the price of
a larger problem. Here we focus on multivalued variables with pairwise
couplings, the setting of Eqs.~\eqref{eq:potts_standard}
and~\eqref{eq:potts_generalized}.

Binary hardware can represent a categorical choice only by distributing it over several spins, and several encodings exist for this purpose~\cite{domain_wall_encoding,binary_integer_encodings}. The most common is the one-hot encoding, which assigns one spin per state, requires exactly one of them to be active, and enforces that requirement through a quadratic penalty on any pattern with zero or several active spins. Its popularity stems from the fact that a pairwise categorical interaction remains pairwise between the spins, so the problem stays a QUBO that any Ising machine can load. The cost of the encoding lies in the search space (Fig.~\ref{fig:one_hot_invalid}). A variable with $q$ states occupies $q$ spins, and of the $2^{q}$ patterns those spins can form only $q$ are valid. For $m$ variables the valid fraction is
\begin{equation}
\frac{\text{encoding-valid states}}{\text{all binary states}}
=
\left(\frac{q}{2^q}\right)^m ,
\label{eq:valid_fraction_multi}
\end{equation}
which shrinks exponentially with $m$ at fixed $q$
(Fig.~\ref{fig:valid_space_collapse}). For example, on
queen13\_13, a graph of 169 vertices and 13 colors, only about one
in $10^{473}$ binary patterns selects exactly one color per vertex.
Even such an encoding can have conflicts. The penalty raises the
energy of invalid patterns, and its weight must be balanced against
the objective. Too small a penalty admits invalid patterns, while
too large a penalty makes it costly to change a color by flipping
one bit at a time.

\subsection{Winner-Take-All Circuits}
\label{subsec:wta_background}

A WTA circuit compares inputs in parallel and lets the strongest
channel suppress its competitors. In the classic current-mode
design of Lazzaro \textit{et al.}~\cite{Lazzaro}, each channel
contributes current to a shared line and senses its voltage.
Increasing one input current raises the line voltage and
inhibits the weaker channels. The length of this line grows
linearly with the number of inputs. The authors demonstrated
operation with more than 170 inputs.

To resolve small input differences in larger arrays, Choi and
Sheu~\cite{choi_sheu_wta_1993} designed a cascade of WTA stages
for up to 1,024 inputs. They kept response time nearly constant
by increasing total bias current in proportion to the number
of cells. Pardo \textit{et al.}~\cite{pardo_wta_2019} combined
a 4,096-input analog stage that identifies candidate winners
with a digital selector that chooses one of them.

Feedback can also control the number of winners. A
$k$-winner-take-all network can select the $k$ largest inputs
using a single shared feedback variable~\cite{wang_guo_kwta_2010}.
The output level and the ease of replacing a winner depend
on the circuit. In Lazzaro's design, the winning voltage varies
logarithmically with the input current~\cite{Lazzaro}.
In hysteretic WTAs, positive feedback stabilizes the winner
but requires a competing input to exceed it by an additional
margin~\cite{indiveri_hysteretic_2001}.

A Potts variable takes one of $q_i$ states. With one channel
per state, a WTA node implements this choice through local
competition without adding a one-hot penalty to the energy.
The selected channel drives other nodes, whose responses in
turn change the inputs to the first node. A central engineering
challenge is to produce and sustain a valid one-hot output
as these inputs change over time.

\subsection{From the Potts Energy to Channel Inputs}
\label{subsec:channel_inputs}

To determine the input to channel $a$ at node $i$, hold the
neighboring states fixed.
The terms in Eq.~\eqref{eq:potts_generalized} that depend on this
choice sum to $-F_{i,a}$, where
\begin{equation}
 F_{i,a}=h_i(a)+\sum_{j\in\mathcal N(i)}J_{ij}(a,x_j).
 \label{eq:field}
\end{equation}
Here $\mathcal N(i)$ is the set of neighbors of $i$. Choosing
the channel with the largest field minimizes the energy with
the neighbors fixed. Each neighbor's one-hot output selects a
single column of its interaction table. The couplers add
the entries in that column to the corresponding channel
inputs at node $i$.

\section{Analog Potts Dynamical System}
\label{sec:architecture}

\begin{figure}[!htb]
    \centering
    \includegraphics[width=\columnwidth]{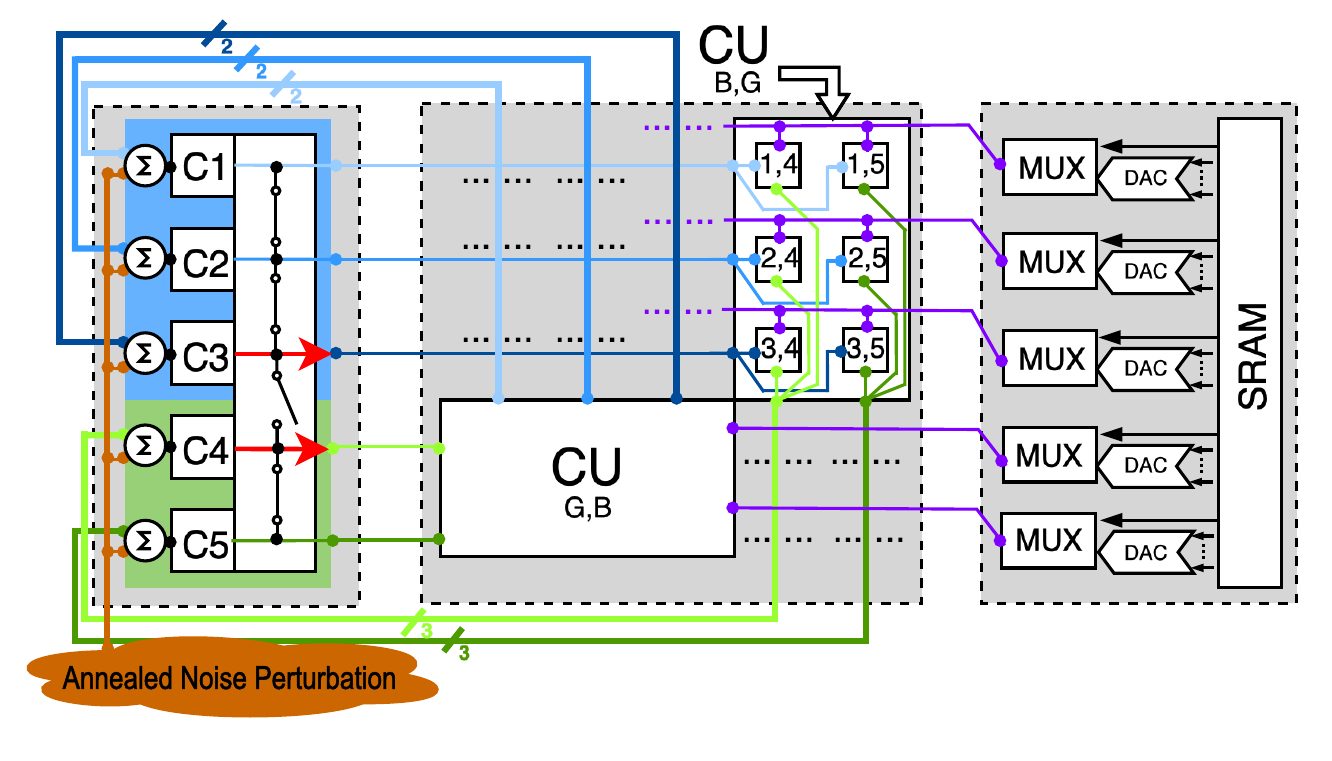}
    \caption{
    The shared DACs program the couplers before a run.
    During evolution the channels drive one another through the
    programmed links.}
    \label{fig:potts_arch}
\end{figure}

Figure~\ref{fig:potts_arch} shows the feedback loop formed by
the WTA nodes and the signed resistive couplers. Every channel
drives its outgoing couplers continuously, including while a
node is changing its winner.

\subsection{System Architecture}

The switches in Fig.~\ref{fig:potts_arch} divide five channels into
two competition groups. The blue node has three states
and the green node has two. In general, a variable with $q_i$ states
uses $q_i$ channels, so the array needs $N_{\mathrm{ch}}=\sum_i q_i$
channels. Two fixed three-channel nodes would leave one of their
six channels unused in this example. Partitioning leaves that channel
available for another node. The partition stays fixed
during a run.

Each nonzero entry of an interaction table enables a coupler in
each direction. The $3\times2$ table in Fig.~\ref{fig:potts_arch}
has six nonzero entries and therefore uses 12 directed couplers.

\subsection{Resistive State-to-State Coupling}

\begin{figure}[!htb]
    \centering
    \includegraphics[width=\columnwidth]{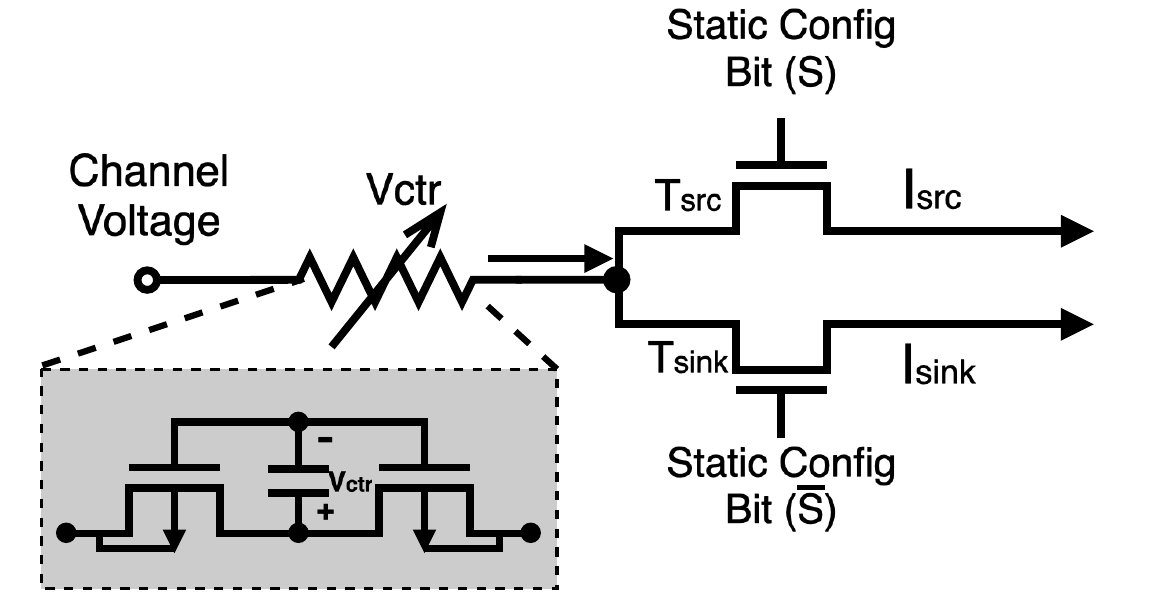}
    \caption{Programmable state-to-state coupling unit.}
    \label{fig:coupling_unit}
\end{figure}

\begin{figure*}[t]
  \centering
  \includegraphics[width=.94\textwidth]{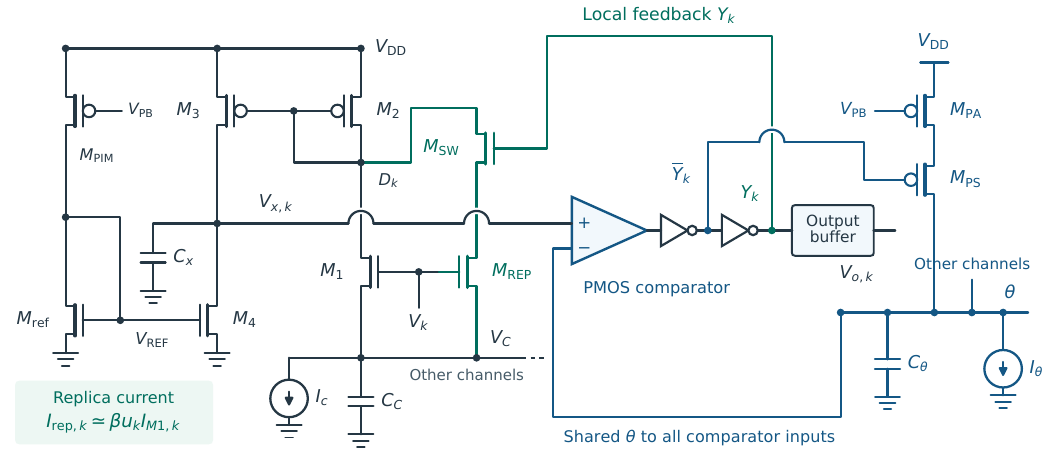}
  \caption{One channel of the proposed WTA circuit. All channels of a
  node share the source voltage $V_C$ and threshold $\theta$.
  The green path enables a replica branch in the selected channel.
  The blue path uses the internal comparator signals to regulate
  $\theta$. A separate buffer drives the external output $V_{o,k}$.}
  \label{fig:wta-circuit}
\end{figure*}

Each enabled coupler consists of a programmable conductance
and a polarity switch (Fig.~\ref{fig:coupling_unit}). A stored
control voltage sets the conductance $1/R$ once per problem.
When channel $b$ of node $j$ wins, its output drives the
coupler at the supply rail. The resulting current has ideal
magnitude $\Vdd/R$. The switch steers this current to the
source or sink input of channel $a$ at node $i$, so the same
unit can favor or penalize a pair of states.

The receiver sums the signed currents and adds the unary bias.
For settled one-hot outputs, its gate voltage is
\begin{equation}
 V_{i,a}=b_i+G_iF_{i,a}.
 \label{eq:gate}
\end{equation}
The common offset $b_i$ and positive gain $G_i$ preserve
the ordering of the fields within a node. During switching,
a coupler carries current in proportion to the instantaneous
buffer voltage. We bound the sum over the full output range
$[0,\Vdd]$ when choosing $b_i$ and $G_i$ so that the gate
voltages stay within the supply rails.

A dense interaction between two nodes requires $2q_iq_j$
directed couplers. Doubling both widths quadruples this count,
making the area and power of a single coupler critical to
scaling. Analog matrix--vector multipliers and programmable
memristor arrays~\cite{pvt_mvm_adcless,cai_memristor_hopfield_2020}
offer ways to pack conductances more densely and reduce
sensitivity to device variation. Adapting these arrays would
require preserving signed current routing and the voltage
resolution needed to distinguish competing channels.

\subsection{Adaptive-Threshold WTA Circuit}
\label{subsec:wta_node}

A WTA node must drive one output high and hold the others
low. As neighboring states change, the comparison voltages
can move together even when the same channel remains strongest.
A fixed threshold can then leave every output low or several
outputs high. In either case the node sends incorrect currents
to its neighbors.

The circuit in Fig.~\ref{fig:wta-circuit} uses two feedback
paths. The shared threshold responds to how many channels
are active. A local replica branch reinforces the selected
channel against small input fluctuations.

\begin{figure*}[t]
  \centering
  \includegraphics[width=.94\textwidth]{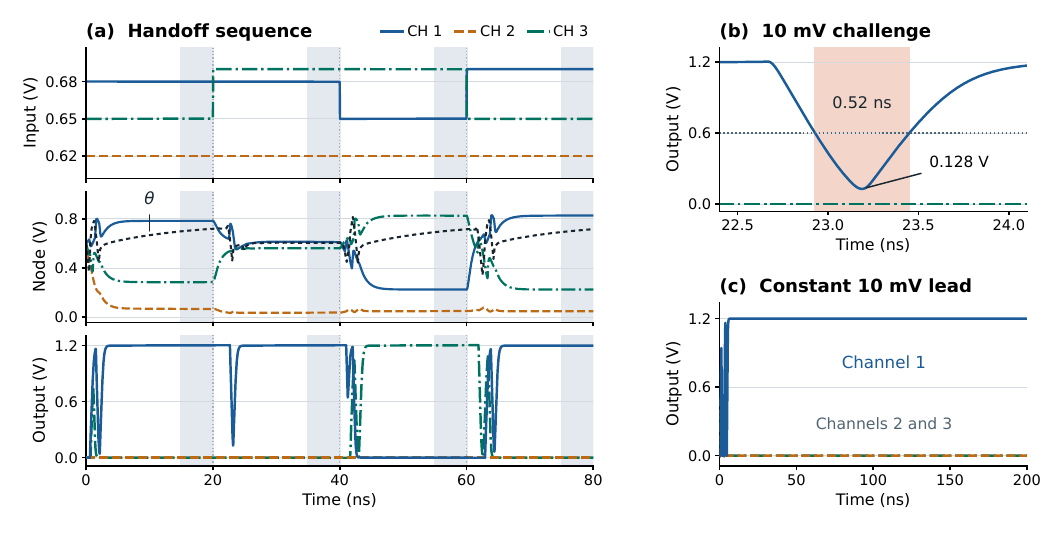}
  \caption{Spectre simulation of the three-channel circuit in
  Fig.~\ref{fig:wta-circuit}. (a) Gate voltages, comparison voltages
  with the shared threshold, and loaded outputs. Shading marks the
  last 5~ns of each interval. (b) During the 10~mV challenge the
  incumbent dips below half supply for 0.52~ns and recovers.
  (c) In a separate startup test, a 10~mV lead selects channel 1.}
  \label{fig:wta-transients}
\end{figure*}

For a node of width $q$, let $V_k$ denote the gate voltage from
Eq.~\eqref{eq:gate}. Transistor $M_1$ converts $V_k$ into a
current. The mirror formed by $M_2$ and $M_3$ charges $C_x$
against the sink set by $M_4$. The comparator senses
$V_{x,k}-\theta$.
Two inverters provide the internal signals $\overline{Y}_k$ and
$Y_k$. A high $Y_k$ closes $M_{\rm SW}$, connecting a replica of
$M_1$ to the mirror input. Let $u_k\in\{0,1\}$ indicate switch closure
and let $\beta_k$ be the ratio of replica to main branch current.
We propose setting this ratio per channel by enabling a subset
of parallel replica transistors before a run.
In the subthreshold approximation, the branch current and the
charge balances at the three internal nodes are
\begin{equation}
\begin{aligned}
 I_k &\simeq A(1+\beta_k u_k)\exp[(V_k-V_C)/s],\\
 C_C\dot V_C &= \sum_{k=1}^{q} I_k-I_C,\\
 C_x\dot V_{x,k} &= I_{3,k}(I_k,V_{x,k})-I_{4,k}(V_{x,k})
                    +\xi_k(t),\\
 C_{\theta,\rm eff}\dot\theta
   &=\sum_{k=1}^{q} I_{{\rm act},k}(\overline Y_k,\theta)-I_\theta .
\end{aligned}
\label{eq:switched}
\end{equation}
Here $A$ and $s$ set the branch current scale and voltage slope,
$I_C$ is the tail current, and $I_{3,k}$ and $I_{4,k}$ are the
charging and discharging currents through $M_3$ and $M_4$.
The optional perturbation current $\xi_k$ enters at $C_x$.
When $\overline Y_k$ goes low, $M_{\rm PS}$ connects the activity
source $M_{\rm PA}$ to the threshold capacitor. The threshold
rises when the enabled sources together exceed the sink
$I_\theta$ and falls when the sink dominates.

In the ideal switch limit, $u_k=1$ for $V_{x,k}>\theta$ and
$u_k=0$ for $V_{x,k}<\theta$, with $\overline Y_k\simeq(1-u_k)\Vdd$.
The normalized output driving
the couplers is $y_k=V_{o,k}/\Vdd$, which approaches $u_k$
as the buffer settles. The internal feedback senses the inverter
outputs before the buffer. The transistor simulations
resolve the device currents and delays that this idealization
leaves implicit.

\subsection{Threshold Regulation and Winner Replacement}
\label{subsec:transistor}

For channel $w$ alone to remain high at equilibrium, the
comparator inputs must satisfy
\begin{equation}
 \max_{k\ne w}V_{x,k}\ \leq\ \theta\ \leq\ V_{x,w},
 \label{eq:threshold_window}
\end{equation}
and the enabled activity source must balance the threshold
sink, up to leakage. When all channels are off, the sink lowers
$\theta$. When several sources supply excess current, $\theta$
rises. The existence of such an operating point
depends on where the source and sink currents balance relative
to the interval in Eq.~\eqref{eq:threshold_window}.

For a selected channel $w$, the strength of reinforcement
sets the input difference needed to reverse the current ordering.
While only its replica is enabled, $V_C$ cancels
from the ratio of two branch currents. A challenger draws more
current when its gate voltage exceeds the incumbent's by more than
\begin{equation}
 \Delta V_{{\rm rep},w}=s\ln(1+\beta_w).
 \label{eq:rep_advantage}
\end{equation}
For $s=41.1$~mV and the common $\beta_k\simeq0.452$ used in
the transistor study, the crossover is approximately 15.3~mV.
It describes the branch currents. The time to replace a winner
also depends on threshold motion and buffer delay.

We simulated three channels in Spectre using TSMC N22 models
at the typical corner, $25\,^{\circ}\mathrm{C}$ and $\Vdd=1.2$~V.
Each output drove 1~pF. We initialized the comparison voltages
and $\theta$ to 0.6~V and all $Y_k$ low, with no annealing
current. We measure settling from initialization or an input
transition until the selected output stays at or above $0.9\Vdd$
and the others at or below $0.1\Vdd$ for the remainder of the interval.

Channel 1 initially led channel 3 by 30~mV
[Fig.~\ref{fig:wta-transients}(a)]. At 20~ns, channel 3 took
a 10~mV lead. The output of channel 1 fell to 0.128~V
but recovered. Increasing the lead to 40~mV at 40~ns transferred
selection to channel 3 in 3.72~ns. Reversing the lead at 60~ns
restored channel 1 in 5.09~ns.

In a separate test with initial gates at 560, 550 and 550~mV,
channel 1 settled in 5.45~ns and remained selected through
200~ns. Thus the cell resolved a small advantage at startup
yet retained an incumbent during a small challenge. Different absolute input levels in the two tests
preclude inferring a hysteresis width.

\begin{table*}[t]
\caption{Graph coloring with $q$ colors. Min and Mean give the
minimum and mean conflict counts over 100 runs.
Zero conflicts indicate a legal coloring. Bold entries identify all methods
that attained the minimum conflict count for each graph.}
\label{tab:graphs}
\centering\small
\setlength{\tabcolsep}{3pt}
\renewcommand{\arraystretch}{1.08}
\begin{tabular*}{\linewidth}{@{\extracolsep{\fill}}lr*{5}{rr}@{}}
\toprule
&&\multicolumn{2}{c}{WTA Potts}&\multicolumn{2}{c}{SA}&
\multicolumn{2}{c}{Ring P-dit~\cite{callahan_coray_pdit_2026}}&
\multicolumn{2}{c}{BRIM}&\multicolumn{2}{c}{OPM}\\
\cmidrule(lr){3-4}\cmidrule(lr){5-6}\cmidrule(lr){7-8}\cmidrule(lr){9-10}\cmidrule(lr){11-12}
Graph & $q$ & Min & Mean & Min & Mean & Min & Mean & Min & Mean & Min & Mean\\
\midrule
queen5\_5 & 5 & \textbf{0} & 0.00 & \textbf{0} & 0.00 & \textbf{0} & 1.37 & \textbf{0} & 5.98 & \textbf{0} & 2.75\\
queen6\_6 & 7 & \textbf{0} & 1.13 & \textbf{0} & 1.23 & 1 & 4.85 & 1 & 4.73 & 3 & 6.09\\
queen7\_7 & 7 & \textbf{0} & 5.85 & \textbf{0} & 7.45 & 8 & 13.81 & 9 & 14.59 & 11 & 15.90\\
queen8\_8 & 9 & \textbf{0} & 1.93 & \textbf{0} & 3.24 & 8 & 13.08 & 8 & 12.62 & 10 & 17.07\\
queen8\_12 & 12 & \textbf{0} & 0.26 & \textbf{0} & 3.41 & 12 & 19.17 & 7 & 12.53 & 18 & 25.75\\
queen9\_9 & 10 & \textbf{0} & 2.26 & 2 & 5.30 & 14 & 19.63 & 10 & 16.30 & 17 & 25.03\\
queen11\_11 & 11 & \textbf{11} & 14.57 & 19 & 23.19 & 37 & 46.80 & 29 & 38.03 & 46 & 55.66\\
queen13\_13 & 13 & \textbf{16} & 19.66 & 30 & 36.35 & 65 & 73.63 & 45 & 54.74 & 72 & 86.08\\
\midrule
myciel3 & 4 & \textbf{0} & 0.00 & \textbf{0} & 0.00 & \textbf{0} & 0.00 & \textbf{0} & 0.05 & \textbf{0} & 0.10\\
myciel4 & 5 & \textbf{0} & 0.00 & \textbf{0} & 0.00 & \textbf{0} & 0.02 & \textbf{0} & 0.35 & \textbf{0} & 0.02\\
myciel5 & 6 & \textbf{0} & 0.00 & \textbf{0} & 0.00 & \textbf{0} & 0.17 & \textbf{0} & 1.74 & \textbf{0} & 0.92\\
myciel6 & 7 & \textbf{0} & 0.00 & \textbf{0} & 0.00 & \textbf{0} & 3.17 & 3 & 10.97 & 2 & 9.17\\
myciel7 & 8 & \textbf{0} & 0.00 & \textbf{0} & 0.31 & 10 & 22.91 & 30 & 55.25 & 36 & 51.82\\
\bottomrule
\end{tabular*}
\end{table*}

\subsection{Programming, Annealing, and Readout}
\label{subsec:perturbation_dynamics}

Before a run, the controller partitions the channel array and
sets the unary biases. Shared digital-to-analog converters
(DACs) program the coupler conductances in sequence, and
switches set their polarities. During the run, outputs drive
the couplers directly, without digitization or digital updates.

To perturb a channel long enough for neighbors to respond,
we inject independent, temporally correlated Gaussian currents at the comparison capacitors~\cite{liu_langevin_annealing_2025,afoakwa_brim_2021} with a linearly decayed amplitude schedule.

\section{Optimization Performance}
\label{sec:experiments}

\subsection{Evaluation Protocol}
\label{subsec:evaluation_protocol}

\textit{Solvers and budgets.}
We use Eq.~\eqref{eq:switched} as the behavioral model for WTA Potts circuit. WTA Potts and the bistable resistively coupled Ising machine
(BRIM)~\cite{afoakwa_brim_2021} each ran for $1~\mu$s of
simulated time with 2~ps steps. BRIM represents each choice
with one bit and penalizes violations of one-hot encoding.
We decode the largest spin in each group and count every run.
Categorical simulated annealing (SA)~\cite{kirkpatrick_sa_1983}
and Ring P-dit~\cite{callahan_coray_pdit_2026} each attempted
10,000 single-site updates. SA proposes any alternative state
uniformly and uses Metropolis acceptance. Ring P-dit proposes
one of two adjacent states in cyclic label order and uses
logistic acceptance. For coloring we also simulated the
oscillator Potts machine (OPM) of Cheng and
Lin~\cite{cheng_lin_opm_2026} for 10,000 normalized time
units. Its equality interaction directly represents a coloring
edge. The protein instances require general state-pair weights.

\textit{Selection and testing.}
For each solver and application, we varied the starting and
ending noise levels or temperatures on a shared grid. We used
50 runs per setting to select a schedule for each instance,
then tested it on 100 new random seeds. We report the minimum
and mean loss across the 100 final assignments.

\begin{figure*}[t]
  \centering
  \includegraphics[width=\textwidth]{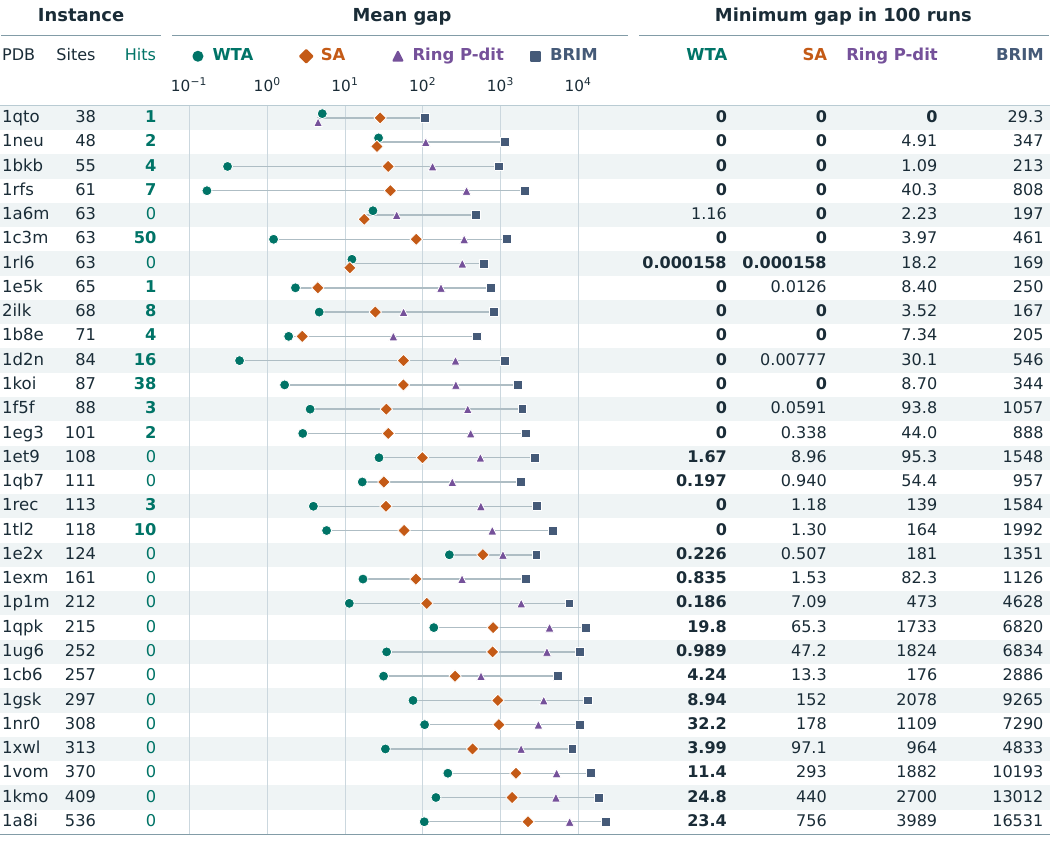}
  \caption{Protein side-chain packing over 100 runs per method.
  Rows are ordered by the number of active sites after pruning.
  Points show mean gaps on a logarithmic scale. The right columns
  show minimum gaps, with the lowest in each row in bold. A zero
  marks an exact optimum. The Hits column counts WTA runs that
  reached the optimum.}
  \label{fig:packing}
\end{figure*}

\subsection{Graph Coloring}
\label{subsec:graph_coloring}

For a prescribed palette of $q$ colors, every vertex has $q$
channels. An edge suppresses only matching colors at its two
ends. Setting $J_{ij}=-1$ on each edge and all biases to zero
in Eq.~\eqref{eq:potts_standard} makes the energy equal to the
number of conflicting edges. A hit is a coloring with zero
conflicts. We tested eight Queen graphs and five Mycielski graphs
from the COLOR collection~\cite{trick_color_instances,subercaseaux_queens_2026}.
Queen graphs contain large cliques, whereas the Mycielski graphs
are triangle-free despite requiring four to eight colors.

WTA Potts and categorical SA matched or beat Ring P-dit,
BRIM and OPM in both minimum and mean conflicts on every
graph (Table~\ref{tab:graphs}). Against SA, WTA achieved
a lower minimum on three graphs and a lower mean on eight,
tying on the rest. Overall, WTA averaged 3.51 conflicts per
run, 43\% fewer than SA's 6.19.

WTA produced 707 legal colorings in 1,300 runs, compared
with 592 for SA. WTA solved all five Mycielski graphs on
every run and six of the eight Queen graphs at least once.
On \texttt{queen8\_12}, both methods found a legal coloring,
but WTA did so 74 times and SA once. On \texttt{queen11\_11}
and \texttt{queen13\_13}, the best WTA runs left 11 and 16
conflicts, respectively, compared with 19 and 30 for SA.

\subsection{Protein Side-Chain Packing}
\label{subsec:packing}

For a fixed protein backbone, each residue can adopt one of
several side-chain orientations, or rotamers. A rotamer that
fits the backbone can clash with a neighboring side chain, so
the choices must be made jointly~\cite{krivov_scwrl4_2009}.
We assign each residue a group of channels, one per available
rotamer. Its unary scores program the biases $h_i(a)$.
The score for each pair of rotamers at interacting sites
programs a separate entry $J_{ij}(a,b)$ in
Eq.~\eqref{eq:potts_generalized}.

We used 30 instances distributed by Sontag \textit{et al.}
from the collection of Yanover \textit{et al.}~\cite{yanover_lp_2006,sontag_cycles_2012,sontag_sidechain_data}.
All methods used the same Goldstein dominance
test~\cite{goldstein_dee_1994} to remove rotamers during pre-processing.
We fixed sites with a single remaining choice and folded their
interactions into neighboring biases. We restored the original
labels and fixed sites before evaluating the full assignment on
the unpruned tables. The gap is the reference maximum score
minus the returned score.

\textit{Channel allocation.}
The 4,859 active sites require between 2 and 41 channels each.
If every site in a protein had the width of its largest
remaining domain, the 30 mappings would reserve 138,452
channel slots in total. Assigning each site its actual width
uses 24,271 slots, a reduction of 82.5\%. This comparison keeps
the pruned domains fixed. It measures the effect of variable
group widths independently of pruning.

\textit{Solution quality.}
WTA Potts attained the smallest gap on 29 of 30 proteins
(Fig.~\ref{fig:packing}), leading outright on 20 and tying
on nine. WTA reached the global optimum on 14 proteins,
compared with nine for SA, one for Ring P-dit and none
for BRIM.

WTA also achieved the lowest mean gap on 26 proteins and
ranked second on the other four. SA led on \texttt{1a6m},
\texttt{1neu} and \texttt{1rl6}, and Ring P-dit led on
\texttt{1qto}. On the largest instance, \texttt{1a8i}, WTA
reduced the mean gap from 2,264.76 for SA to 104.80.
The minimum gap fell from 756.16 with SA to 23.38 with WTA.

\section{Discussion}
\label{sec:discussion}

\subsection{Representing a Categorical Choice}

A change of state in a one-hot Ising encoding requires one
spin to turn off and another to turn on. If the two switch
at different times, the intermediate pattern incurs a penalty
even when the new choice improves the objective.

BRIM ended with an invalid one-hot pattern at one or more
sites in 810 of 1,300 graph runs and 1,236 of 3,000 protein
runs. WTA implements competition within each node, leaving
the couplers free to represent problem interactions.

The choice of transitions also matters. Ring P-dit moves
only between adjacent labels, so reaching a favorable state
can require a sequence of unfavorable moves. Categorical SA
can propose any alternative directly. WTA lets all alternatives
compete at once.

\subsection{Parallel Competition and Sequential Search}

On each of the ten largest proteins by active site count,
WTA reduced the mean gap by more than 82\% relative to SA.
The largest instance, \texttt{1a8i}, illustrates the difference
in how the two solvers use their run budgets. All 100 SA
runs visited every active site, yet 10,000 proposals across
536 sites gave each site just 18.7 attempts on average.

WTA dedicates 3,369 channels to those same sites. When one
site changes its choice, the currents at neighboring sites
change directly. All affected channels can respond in parallel
without waiting for their site to be selected again.

\subsection{Setting the Reinforcement Margin}

To protect a winner against small fluctuations while allowing
a better state to take over, the reinforcement margin must stay
below the smallest voltage lead that signals an improvement.
For coloring, one fewer
conflict raises the field by one unit. A margin below $G_i$
therefore preserves every strict single-vertex improvement
under the equilibrium assumptions of Appendix~\ref{app:selection}.

In packing, large interaction terms can nearly cancel. The
smallest positive difference between complete local scores
can be much smaller than the weakest coupling. Even if the
circuit resolves every such difference, a better assignment
may require several nodes to change together.

Equation~\eqref{eq:rep_advantage} sets the reinforcement
margin at the input gates. The annealing current enters
downstream at $C_x$, where it can perturb the competition
without changing the programmed weights.

\subsection{Autonomous Analog Evolution}

During an anneal, the proposed array communicates through
coupler currents. The controller can program the conductances
beforehand and sense the final outputs afterward. Other
implementations put conversion inside the feedback loop.
In a 250-device probabilistic Ising machine, analog-to-digital
converters (ADCs) sample magnetic tunnel junctions for an FPGA,
and DACs set the next switching trial~\cite{yang_mtj_2026}.
In the single-photon prototype of Whitehead \textit{et al.},
detector pulses are ignored during the serial update of 16 DACs.
That update takes 16 cycles at 50~MHz, or 320~ns on their
board~\cite{spad_potts_annealer}.

The cost of conversion depends on the implementation. In the
16~nm memristor Ising design estimate of Jiang \textit{et al.},
the ADC accounts for 96.5\% of the area of the blocks listed in
their Supplementary Table~S1 and 54.3\% of estimated energy per
iteration~\cite{jiang_qpa_2023}. Direct resistive coupling in WTA Potts
eliminates these conversions from the feedback loop.

\subsection{Related Works}

Coupled oscillator machines encode a variable in the phase
of an oscillator~\cite{moy_oscillator_2022,cheng_lin_opm_2026}.
Our array gives each state a separate output, so a conductance
can directly connect any pair of states.

In concurrent work, De Prins \textit{et al.} introduced the
simplex Potts machine~\cite{deprins_simplex_2026}, which
places the states at the vertices of a regular simplex. Their
analog circuit and ours both use WTA cells to communicate
one-hot decisions without multibit converters in the feedback
loop. However, our work also addresses how one
array can be partitioned to support nodes of unequal width and how each partitioned node can successfully identify the winner as their weighted inputs change. All 30 side-chain packing instances require different numbers of choices at different sites. In \texttt{1kmo}, for example, the 409 active sites have 2 to 41 choices each. At programming time, reconfigurable boundaries allocate 2,582 channels to these sites, compared with 16,769 if each reserved 41. During the search, a change in a neighbor's state selects a different set of fixed conductances. Each node adapts its own threshold to sustain a single winner, raising it when several channels are active and lowering it when none are active.

\section{Conclusion}
\label{sec:conclusion}

WTA Potts implements categorical choices directly in hardware.
Programmable boundaries allocate one channel per choice.
A local threshold regulates competition as inputs change,
and the reinforcement margin sets how readily a new winner
can take over.

WTA Potts matched or beat every competing heuristic on both
minimum and mean conflicts across all 13 graphs. It attained
the lowest gap on 29 of 30 proteins, including ties, and the
lowest mean gap on 26. Matching node widths to the available
rotamers saved 82.5\% of the channels required by fixed-width
nodes. One reconfigurable array thus supports both uniform
graph constraints and weighted molecular interactions.

\appendix

\section{Local selection in the switched circuit}
\label{app:selection}

At equilibrium with a fixed switch pattern, the source
balance in Eq.~\eqref{eq:switched} sets the total current to
$I_C$. Eliminating $V_C$ gives
\begin{equation}
 I_k^\star=I_C
 \frac{(1+\beta_k u_k)\exp(V_k/s)}
 {\sum_b(1+\beta_b u_b)\exp(V_b/s)} .
 \label{eq:branch_share}
\end{equation}
Reinforcement thus changes the division of a fixed current.
For an incumbent $w$ and a challenger $a$ with $u_w=1$ and
$u_a=0$, the ratio $I_a^\star/I_w^\star$ is
$\exp[(V_a-V_w)/s]/(1+\beta_w)$. Equating the two currents gives
Eq.~\eqref{eq:rep_advantage}.

Consider a noiseless equilibrium in which each node has exactly
one active switch and the buffered outputs are ideal one-hot
signals. Assume matched branches whose equilibrium comparison
voltages increase strictly with branch current. If node $i$
selects $w$, Eq.~\eqref{eq:threshold_window} requires
$I_w^\star\ge I_a^\star$ for every other channel $a$. With the
positive gain in Eq.~\eqref{eq:gate}, this implies
\begin{equation}
 \max_{a\in\mathcal S_i} F_{i,a}-F_{i,w}
 \ \leq\ \frac{s\ln(1+\beta_w)}{G_i}.
 \label{eq:local_bound}
\end{equation}
At one-hot inputs the left side is the largest possible
decrease in the discrete energy from changing only node $i$.
Let $\delta_i$ be the smallest strictly positive difference
between two fields at node $i$ over one-hot neighbor assignments.
If $s\ln(1+\beta_w)<G_i\delta_i$ for every possible winner
$w$, the left side of Eq.~\eqref{eq:local_bound} must vanish.
Thus no single-node change can lower the energy at such an
equilibrium.

% \section*{Code and data availability}
% The following link contains the source code and the data used in this study: {\url{https://github.com/ur-acal/WTA_Potts}\par}

\bibliography{references}
\end{document}